\documentclass[12pt, a4paper]{article}

\usepackage{amssymb}
\usepackage{matlab-prettifier}
\usepackage{amsmath,mathtools}
\usepackage{float}
\usepackage{graphicx} 
\usepackage{amsthm}
\usepackage{amssymb}
\usepackage{cancel}
\usepackage[hidelinks]{hyperref}
\usepackage{cleveref}
\usepackage{color}
\usepackage[square,numbers,sort&compress]{natbib}
\usepackage{comment}
\usepackage{rotating} 
\usepackage[a4paper,margin=1in]{geometry}
\usepackage{microtype}
\usepackage[position=top]{subcaption}
\DeclareCaptionLabelFormat{boldparens}{\textbf{(#2)}} 
\usepackage{authblk} 
\usepackage{algorithm}
\usepackage{algorithmic}

\definecolor{codegreen}{rgb}{0,0.6,0}
\definecolor{codegray}{rgb}{0.5,0.5,0.5}
\definecolor{codepurple}{rgb}{0.58,0,0.82}
\definecolor{backcolour}{rgb}{0.95,0.95,0.92}
\usepackage{listings} 

\lstdefinestyle{matlabstyle}{
    backgroundcolor=\color{backcolour},   
    commentstyle=\color{codegreen},
    keywordstyle=\color{magenta},
    numberstyle=\tiny\color{codegray},
    stringstyle=\color{codepurple},
    basicstyle=\ttfamily\footnotesize,
    breakatwhitespace=false,         
    breaklines=true,                 
    captionpos=b,                    
    keepspaces=true,                 
    numbers=left,                    
    numbersep=5pt,                  
    showspaces=false,                
    showstringspaces=false,
    showtabs=false,                  
    tabsize=2,
    language=Matlab
}
\newcommand{\paren}[1]{\left({#1}\right)}

\newcommand{\braces}[1]{\left\lbrace{#1}\right\rbrace}

\newcommand{\bs}[1]{\boldsymbol{#1}} 

\title{Computational models for the adhesion of bio-inspired fibrillar arrays with defects}

\author[1,a,*]{Daniele Agostinelli}
\author[2]{Mohammad Shojaeifard}
\author[2,*]{Mattia Bacca}

\affil[1]{Department of Industrial Engineering and Mathematical Sciences, Università Politecnica delle Marche, Via Brecce Bianche, 12, Ancona, 60131, Italy}
\affil[a]{Current address: Centre Borelli, ENS Paris-Saclay, Université Paris-Saclay, 4, avenue des Sciences, Gif-sur-Yvette, 91190, France}
\affil[2]{Mechanical Engineering Department, University of British Columbia, Vancouver BC, V6T1Z4, Canada}
\affil[*]{corresponding authors: d.agostinelli@univpm.it, mbacca@mech.ubc.ca}
\date{\today}

\begin{document}

\maketitle

\begin{abstract}
Bio-inspired fibrillar adhesives rely on the principle of contact splitting to achieve robust attachment. Analytical solutions exist for ideal scenarios, but predicting the failure mechanics of large, discrete arrays requires numerical approaches. 
We present a unified, open-source computational framework to simulate the adhesive behavior of fibrillar arrays and investigate the effect on adhesion performance of various topological and mechanical properties, and imperfections such as interfacial misalignment and the presence of macroscopic defects. The model simulates quasi-static detachment of a discrete mechanical adhesive where fibrils are coupled through an elastic half-space. We propose an event-driven algorithm with two possible approaches: a direct method based on the Cholesky factorization (feasible for small systems), or the Preconditioned Conjugate Gradient (PCG) method combined with the evaluation of the matrix-vector product via the Fast Fourier Transform (FFT). To maximize accessibility, we implement the framework in both MATLAB and Python, with the Python implementation featuring a Graphical User Interface (GUI). This tool is designed to reduce the entry barrier for students and researchers exploring adhesive mechanics, while also serving as a robust data-generation engine for emerging data-driven and machine learning applications. 
The code is available at \url{https://github.com/daniele-agostinelli/fibrillar-adhesive}.
\end{abstract}

\section{Introduction}

The adhesive capabilities of geckos and other animal species have inspired and fascinated scientists for decades~\cite{Arzt2003,Kamperman2010,wang2026b}. These systems rely on a hierarchical architecture of fibrillar structures to generate adhesion via weak van der Waals interactions~\cite{Autumn2002}.
This principle, known as \textit{contact splitting}~\cite{Kamperman2010}, exploits the division of the contact area into discrete sub-contacts to make the system tolerant to flaws and roughness~\cite{Gao2004,Gao2005,Gorb2006}. 

The adhesion strength is inversely proportional to the fibril contact size~\cite{Arzt2003}, saturating in the limit of Equal Load Sharing (ELS)~\cite{Gao2004,Gao2005}, a state where all fibrils sustain identical loads and detach simultaneously. While the adhesion strength is theoretically characterized by the relative compliance between the fibrils and the backing layer (defined by the dimensionless parameter $\beta$ introduced in~\cite{Long2008}), the adhesive performance is compromised by other factors, such as geometries~\cite{DelCampo2007,Spuskanyuk2008}, interfacial misalignment~\cite{Bacca2016}, and the presence of microscopic~\cite{Carbone2004,McMeeking2008,Khaled2013,Aksak2014,Betegon2025} or macroscopic~\cite{Agostinelli2025} defects. 

Although analytical solutions exist for idealized cases, such as the rigid backing layer limit~\cite{Long2008,Bacca2016}, more complex scenarios require numerical simulation. Standard Finite Element Analysis is appropriate for single-fibril mechanics~\cite{Tang2005,Spuskanyuk2008,Khaled2013,Benvidi2021,Son2021,Violano2024,Jones2024,Betegon2025}, but is computationally prohibitive for large discrete arrays. Consequently, whole-array modeling has relied on simplified elastic foundation approximations~\cite{Long2008}, or on boundary element formulations where fibrils act as discrete surface tractions on an elastic half-space~\cite{Noderer2007}. The latter approach allows efficient numerical solutions based on the Green's function superposition~\cite{Guidoni2010,Bacca2016}, particularly when accelerated by Fast Fourier Transforms (FFT) to handle large interaction matrices~\cite{He2020,Agostinelli2025}. 

Despite the utility of the numerical schemes used in the literature, their implementation details remain a barrier for students and researchers approaching the field. In this paper, we present a unified implementation of a discrete fibrillar adhesive model on an infinitely
thick backing layer, integrating features previously considered in separate frameworks~\cite{Bacca2016,Agostinelli2025}. We provide the computational model in both MATLAB and Python. In particular, the Python implementation of the model is also equipped with a Graphical User Interface (GUI). The code allows the user to explore various scenarios regarding: (i) topology, i.e., fibrils can be arranged in square or triangular lattices, within circular or square adhesives; (ii) mechanical parameters, e.g., the backing layer compliance can be set arbitrarily, including the special case of the theoretical rigid limit; (iii) introduction of imperfections as circular macroscopic defects~\cite{Agostinelli2025} and interfacial misalignment~\cite{Bacca2016}; (iv) optimal graded stiffness proposed in~\cite{Bacca2016} to recover ELS; (v) two numerical approaches to simulate the quasi-static detachment of the fibrillar adhesive from a rigid substrate, i.e., either a direct method based on the Cholesky factorization (ideal for small systems) or an FFT-based Preconditioned Conjugate Gradient (PCG) method for large-scale arrays.

This open-source framework serves both as an educational tool to facilitate the understanding of adhesive mechanics, and as a data generator for emerging machine learning-based approaches~\cite{Shojaeifard2025}.

\section{The discrete fibrillar adhesive model}
\label{sec:model}
\subsection{Model geometry and mechanics}
We consider an adhesive consisting of $N$ cylindrical fibrils of radius $a$ and length $h$, arranged on a regular lattice (square or triangular) with a nearest-neighbor spacing $d$. Fibrils are attached to an infinitely thick backing layer, modeled as a linear elastic half-space with Young's modulus $E$ and Poisson's ratio $\nu$. We denote by $E_i$ the Young's modulus of fibril $i$ and we define the harmonic mean of their moduli, $E_f=1/\langle 1/E_i \rangle$.

\begin{figure}[!h]
    \centering
    \includegraphics[width=1\linewidth]{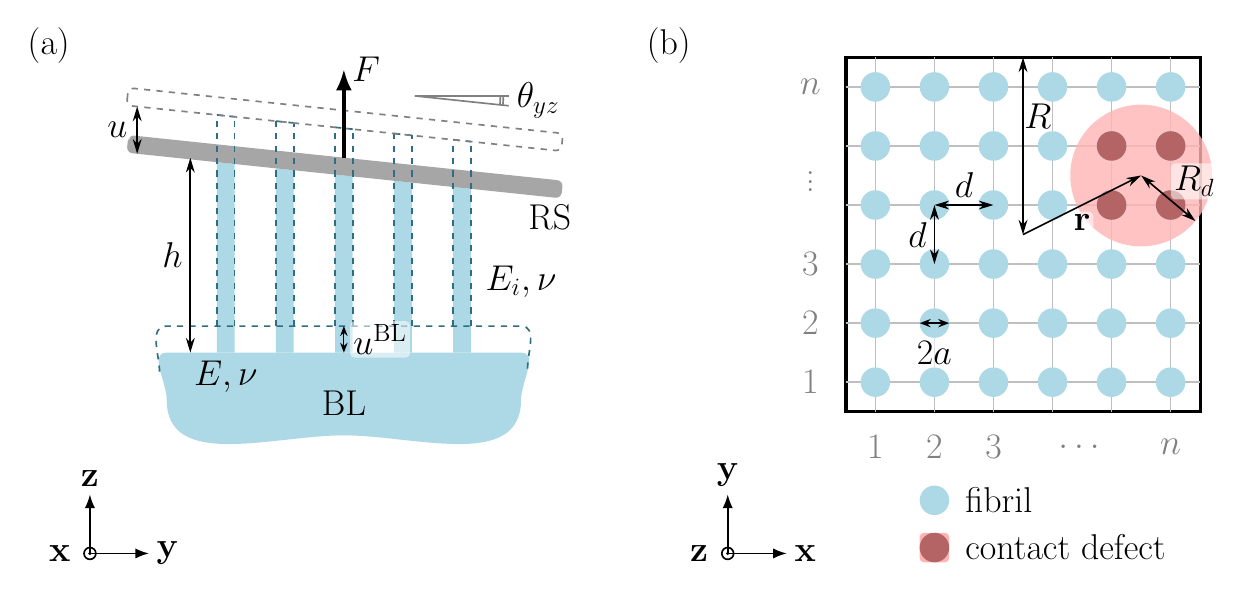}
    \caption{Side (a) and top (b) views of a square adhesive system. Each fibril $i$ and the backing layer (BL) are modeled as linear elastic, isotropic media, with Poisson ratio $\nu$ and Young's moduli $E_i$ and $E$, respectively. Each fibril is in contact with a rigid surface (RS) with misalignment angles $\theta_{yz}$ and $\theta_{xz}$ (not shown), and a tensile force $F$ applied to the RS produces a relative displacement $u=u^{\text{BL}}+u^{\text{fib}}$.
    Fibrils are cylinders with diameter $2a$, arranged uniformly with spacing $d$. The adhesive has a circular defect of radius $R_d$ such that all fibrils within the defect region are detached. $\mathbf{r}=(r_x,r_y)$ is the vector from the adhesive center to the defect center. The parameter $\delta=(R_d/R)^2$ is proportional to the ratio of the defect area to the adhesive area.}
    \label{fig:adhesive system}
\end{figure}

A rigid surface (RS) is initially in contact with the adhesive with misalignment angles $\theta_{xz}$ and $\theta_{yz}$, as shown in Fig.~\ref{fig:adhesive system}a. The adhesive might present a circular defect of radius $R_d= \sqrt{\delta}R$, where $2R$ is either the diameter of the adhesive (if it is a circle) or its side length (if it is a square), and the defect center is determined by a position vector $\mathbf{r} = R\,\bar{\mathbf{r}}$ from the center of the adhesive, as illustrated in Fig.~\ref{fig:adhesive system}b. In this case, we denote by $N_0$ the number of fibrils in the defect-free adhesive, while $N$ is the number of initially active fibrils. Then, we define the effective fraction of removed fibrils as $\delta_\text{eff}:=1- N/N_0$, which in general differs from $\delta$ (e.g., a semicircular defect centered on the edge of a square adhesive removes $\pi\delta/8$ of the fibrils). 

At any active site $\mathbf{x}_i= (x_i, y_i)$, the rigid surface imposes a prescribed displacement
\begin{equation}\label{eq:RS displacement}
    u_i = u_0 - (x_i - x^*) \tan\theta_{xz} - (y_i - y^*) \tan\theta_{yz},
\end{equation}
where $\mathbf{x}^*=(x^*,y^*)$ is the position of a fibril in the initial attached (active) set $\mathcal{A}_0$ that is among the most stretched, with a displacement $u_0$. 
This reference fibril is fixed on the initial configuration and is not updated during detachment, so that changing the reference point would shift $u_0$ by a constant, without altering the imposed displacement field $u_i$, and hence the forces.

\subsection{Governing equations}
The total displacement $u_i$ is accommodated by the superposition of the local elastic elongation of the fibril, $u_i^\text{fib}$, and the nonlocal deformation of the backing layer, $u_i^{\text{BL}}$. The fibril deformation is modeled as a linear elastic extension dependent on its local modulus $E_i$, i.e.,
\begin{equation}\label{eq:displacement fibril}
    u_i^{\text{fib}} = C^\text{fib}_i f_i, \quad C^\text{fib}_i = \frac{h}{\pi a^2 E_i}.
\end{equation}
The backing layer deformation couples all attached fibrils through the Boussinesq Green's function for a surface point load~\cite{Johnson1987}, i.e.,
\begin{equation}
  u_i^{\text{BL}}  = \sum_{j \in \mathcal{A}} C_{ij}^{\text{BL}} f_j, \quad C_{ij}^{\text{BL}} = 
    \begin{cases} 
        \frac{1-\nu^2}{\pi E} \frac{1}{r_{ij}}, & i \neq j, \\
        \frac{16(1-\nu^2)}{3\pi^2 a E }, & i = j ,
    \end{cases}
    \label{eq:greens}
\end{equation}
where $r_{ij}=\vert\vert\mathbf{x}_i-\mathbf{x}_j\vert\vert_2$ is the distance between the centers of the $i$-th and $j$-th fibrils, $f_j$ is the tensile force acting on the $j$-th fibril and $\mathcal{A}$ is the set of currently attached (active) fibrils. Requiring that $u_i= u_i^{\text{fib}}+u_i^{\text{BL}}$, we obtain the governing linear system for the unknown forces $f_j$, i.e., 
\begin{equation}\label{eq:governing_dimensional}
\sum_{j \in \mathcal{A}} \left( C_{ij}^{\text{BL}} + \delta_{ij} C^{\text{fib}}_i \right) f_j = u_0 - (x_i - x^*) \tan\theta_{xz} - (y_i - y^*) \tan\theta_{yz}, \quad \forall i \in \mathcal{A},
\end{equation}
where $\delta_{ij}$ is the Kronecker delta.

\subsection{Dimensionless formulation}
We define the characteristic displacement based on the critical detachment stretch of a reference fibril, $u_{\text{ref}} = C^{\text{ref}} f_{\text{max}}$, where $C^{\text{ref}}= h/(\pi a^2 E_f)$. Denoting by a tilde ($\,\tilde{}\,$) the normalization of lengths by the fibril radius $a$ (i.e., $\tilde{d}=d/a$, $\tilde{r}_{ij}=r_{ij}/a$, and $\tilde{h}=h/a$) and forces by $f_{\text{max}}$, the system becomes
\begin{equation}\label{eq:nondimensional system}
\hat{u}_{i} = \sum_{j \in \mathcal{A}} \tilde{C}_{ij} \tilde{f}_j, \qquad \tilde{C}_{ij} = \tilde C_{ij}^{\text{BL}} + \tilde C^{\text{fib}}_i \delta_{ij} ,
\end{equation}
where $\hat{u}_i = u_i/u_{\text{ref}}$, $\tilde{f}_j = f_j/f_{\text{max}}$, and the components of the dimensionless compliance are
\begin{equation}\label{eq:dimensionless compliance}
    \tilde C_{i}^{\text{fib}} = \frac{E_f}{E_i}, \qquad
    \tilde C_{ij}^{\text{BL}} = \paren{1-\nu^2} \frac{ E_f}{E \tilde h} \, \tilde C^\text{BL}_{0,ij}, \quad \text{ with } \quad
    \tilde C^\text{BL}_{0,ij} =     
    \begin{cases}      
        \frac{1}{\tilde{r}_{ij}}, & i \neq j, \\     
        \frac{16}{3\pi}, & i = j.
    \end{cases}
\end{equation}

Dividing Eq.~\eqref{eq:RS displacement} by $u_{\text{ref}}$, the dimensionless prescribed displacement is given by
\begin{equation}\label{eq:RS displacement - Lambda}
    \hat u_i = \hat u_0 - \left[(\bar x_i-\bar x^*)\,\Lambda_{xz}+(\bar y_i-\bar y^*)\,\Lambda_{yz}\right],
    \quad  \Lambda_{xz} := \tilde d\,s\tan\theta_{xz} , \quad  \Lambda_{yz} :=  \tilde d\,s\tan\theta_{yz},
\end{equation}
where $\bar x=x/d$ is the coordinate in units of the lattice spacing, and $s:=a/u_{\text{ref}}=\pi a^2E_f/(\tilde h f_{\text{max}})$ is a fibril parameter. Therefore, the misalignment is expressed through the two dimensionless numbers, $\Lambda_{xz}$ and $\Lambda_{yz}$, which represent the stretch difference between neighboring fibrils. 

We quantify the adhesion efficiency by means of the normalized pull-off force $\bar{F} = \max(\sum_j f_j) / (N_0 f_{\text{max}})$, where $N_0$ is the number of fibrils of the defect-free adhesive. In the defect-free case $\bar{F}=1$ corresponds to Equal Load Sharing (ELS); in the presence of a defect, $\bar F\le 1-\delta_{\text{eff}}$, where $\delta_\text{eff}= 1-N/N_0$.

The detachment behavior is governed by the structural compliance parameter $\beta$, which characterizes the relative stiffness of the backing layer and fibrils as a function of the geometric stiffness parameter $\alpha$, i.e.,
\begin{equation}\label{eq:beta_alpha}
    \beta = c(\alpha) - \frac{\alpha}{2} c'(\alpha), \quad \text{with} \quad \alpha = (1+\nu) \frac{E_f}{E \tilde{h}} \frac{n}{p \tilde{d}},
\end{equation}
where $n$ is the number of fibrils along the diameter, $p=2$ (resp. $\sqrt{3}$) for square (resp. triangular) lattices, $c(\alpha) \approx (\pi^2 \alpha^2 + 46.4 \alpha + 16)/(4\alpha + 16)$ is the structural compliance~\cite{Long2008}, and $c'(\alpha)$ denotes its derivative with respect to $\alpha$.  Since $\alpha$ is proportional to the ratio $E_f/E$ between the fibril and the backing layer moduli, it has a direct physical interpretation ($\alpha\to0$: rigid backing layer; large $\alpha$: compliant backing layer), whereas $\beta(\alpha)$ is the effective compliance that governs the pull-off force. 

By expressing the ratio $E_f / (E \tilde{h})$ in terms of $\alpha$, the dimensionless compliance matrix decouples into a diagonal matrix representing the local relative fibril compliance $ \tilde C_{i}^{\text{fib}} = E_f/E_i$, and an $\alpha$-scaled backing layer term, i.e.,
\begin{equation}\label{eq:dimless compliance matrix}
    \tilde{C}_{ij} = \tilde C_i^{\text{fib}} \delta_{ij}  + \hat{\alpha}  \, \tilde C^\text{BL}_{0,ij},
    \qquad  
    \hat{\alpha} := \alpha (1-\nu){p \tilde{d}}/{n} .
\end{equation}

The model is therefore completely determined by the geometry, by $\beta$ (equivalently $\hat\alpha$, together with $\nu$) and by the signed pair $(\Lambda_{xz},\Lambda_{yz})$.
The rigid backing layer (RBL) limit, $E\to\infty$, is recovered for $\alpha \to 0$ (equivalently, $\beta \to 1$), at any misalignment $(\Lambda_{xz},\Lambda_{yz})$. In this case, the backing layer interactions vanish and $\tilde f_i=\hat u_i/  \tilde C_{i}^{\text{fib}}$: aligned loading yields ELS, whereas misalignment makes the forces unequal and reduces the pull-off force. In contrast, high values of $\alpha$ ($\beta \gg 1$) correspond to a compliant, crack-like regime~\cite{Long2008,Agostinelli2025}.

\subsection{Optimal graded stiffness}\label{sec:optimal graded stiffness}
We can modulate the compliance of each fibril to compensate for boundary edge effects (lack of neighbors) and macroscopic interfacial tilt~\cite{Bacca2016}. In particular, we achieve ELS by tailoring the relative fibril compliance as
\begin{equation}\label{eq:optimal graded stiffness}
\tilde C_{i}^{\text{fib}} = 1 + \hat{\alpha} \left( \langle \psi \rangle - \psi_i \right) + \Lambda_{xz} \left(\langle \bar{x} \rangle -\bar{x}_i\right) + \Lambda_{yz} \left(\langle \bar{y} \rangle -\bar{y}_i\right),
\end{equation}
where $\langle\cdot \rangle$ denotes the average over all active fibrils, $\psi_i = \sum_{j\in \mathcal{A}\setminus \left\lbrace i \right\rbrace}  \tilde C_{0,ij}^{\text{BL}} $ is an interaction potential that quantifies the local density of active neighbors, and $\Lambda_{xz},\Lambda_{yz}$ are defined in Eq.~\eqref{eq:RS displacement - Lambda}. 
Equation~\eqref{eq:optimal graded stiffness} is derived by imposing $\tilde f_i=1$ on all fibrils at the same critical displacement $\hat{u}_0$ and using the fact that $\langle \tilde C_i^\text{fib}\rangle = \langle 1/E_i\rangle E_f = 1$, and gives a physical stiffness only if $ \tilde C_{i}^{\text{fib}} >0,\, \forall i$~\cite{Bacca2016}. 
The first term compensates for edge effects and vanishes in the RBL limit, in which grading only compensates for the misalignment.

\subsection{Simulation algorithm}
The detachment process is simulated using a quasi-static, event-driven scheme. For a fixed set of attached fibrils $\mathcal{A}$ the response is linear in $\hat u_0$ and, by superposition, $\tilde f_i(\hat u_0)=\hat u_0\,\tilde f_{\text{flat},i}+\tilde f_{\text{tilt},i}$, where $\tilde{\mathbf f}_{\text{flat}}$ and $\tilde{\mathbf f}_{\text{tilt}}$ solve Eq.~\eqref{eq:nondimensional system} for a uniform displacement ($\hat u_i=1$) and for the misalignment profile (Eq.~\eqref{eq:RS displacement - Lambda} with $\hat u_0=0$), respectively. Unlike fixed displacement-stepping methods, we compute the displacement required to detach the next fibril. The simulation proceeds through the following steps.
\begin{enumerate}
\item Initialization. We set $\mathcal{A}=\mathcal{A}_0$, i.e., all fibrils within the adhesive boundaries and outside the defect region, and $\hat u_0=0$.
\item Linear solutions. We compute $\tilde{\mathbf f}_{\text{flat}}$ and $\tilde{\mathbf f}_{\text{tilt}}$ on $\mathcal{A}$ from Eq.~\eqref{eq:nondimensional system}. 
\item Avalanche. If $\max_{i\in\mathcal{A}}\tilde f_i(\hat u_0)\ge1$, we detach, at fixed $\hat u_0$, the most loaded fibril together with the fibrils carrying the same load within a relative tolerance (or alternatively, we detach all the overloaded fibrils), and return to Step~2.
\item Update and next critical event. If $\max_{i\in\mathcal{A}}\tilde f_i(\hat u_0)<1$, i.e., the configuration is stable, we record the post-avalanche force (if an avalanche has just occurred). Then, for all $i\in\mathcal{A}$ with $\tilde f_{\text{flat},i}>0$, we compute $\hat u_{\text{crit},i}=(1-\tilde f_{\text{tilt},i})/\tilde f_{\text{flat},i}$ and advance $\hat u_0$ to $\min_i \hat u_{\text{crit},i}$. We record the pre-event force $\sum_{i\in\mathcal{A}}\tilde f_i$ and continue from Step~3, where the fibril reaching $\tilde f_i=1$ is detached. 
\item Termination. The loop ends when all fibrils are detached ($\mathcal{A}=\emptyset$). The pull-off force $\bar F$ is the maximum of the recorded forces and $\hat u_0^*$ is the corresponding displacement.
\end{enumerate}

\section{Implementation}\label{sec:implementation}
In this section, we implement the model in a unified computational framework to simulate the detachment and evaluate the performance of fibrillar adhesives with different features such as size, topology, and imperfections (misalignment and macroscopic defects). For simplicity, we detail the code in the MATLAB syntax, although we provide an equivalent Python implementation of the framework. Table~\ref{tab:variables} summarizes the key physical parameters, their corresponding variable names in the MATLAB code, and their typical values.

\subsection{Code structure}
The code consists of one main script and four functional modules (geometry, kernel, solver, and output).

\begin{verbatim}
/Fibrillar adhesion model
|-- /modules                    
|   |-- geometry.m              % Module 1: generate grids and masks
|   |-- kernel.m                % Module 2: construction of matrix/kernel
|   |-- solver.m                % Module 3: event-driven loop
|   |-- output.m                % Module 4: plot and save
|-- main.m                      % Setup problem and run solver
\end{verbatim}

The \texttt{main.m} script first defines the configuration structure \texttt{P}, which encapsulates all user-defined variables, from geometric attributes to mechanical properties and solver algorithmic choices (Table~\ref{tab:variables}).
In particular, the model is completely determined by the geometry, the backing layer (through $\beta$ or $\alpha$, together with $\nu$), and the misalignment (through $\Lambda_{xz}$ and $\Lambda_{yz}$, or the angles $\theta_{xz}$ and $\theta_{yz}$, and the fibril parameter $s$).

Once all parameters are defined, the script calls the modules described in the following sections in the order of the workflow. It initializes the grid coordinates and the topological masks (\texttt{geometry}, section~\ref{sec:geometry}), builds the compliance operator (\texttt{kernel}, section~\ref{sec:kernel}), runs the event-driven detachment simulation (\texttt{solver}, section~\ref{sec:solver}), and eventually plots and saves the results (\texttt{output}, section~\ref{sec:output}).

\begin{table}[!h]
    \centering
    \caption{Definition of physical parameters and their mapping to the MATLAB code variables, which are stored in a structure array \texttt{P}.}
    \label{tab:variables}
    \small
    \renewcommand{\arraystretch}{1.2}
    \begin{tabular}{l l p{5.55cm} l}
        \hline
        \textbf{Symbol} & \textbf{Code variable} & \textbf{Description} & \textbf{Values} \\
        \hline
        \multicolumn{4}{l}{\textit{Geometry and topology}} \\
        - & \texttt{P.shape} & Shape of the adhesive & \texttt{'circ', 'square'} \\
        - & \texttt{P.fib\_distr} & Local arrangement of fibrils & \texttt{'square', 'triang'} \\
        $\tilde{d}$ & \texttt{P.d\_a} & Lattice spacing ($d/a$) & $\left[2,5\right]$ \\
        $n$ & \texttt{P.n} & Number of fibrils along the characteristic dimension (diameter/side) & $\left[10,10^3\right]$ \\
        
        \multicolumn{4}{l}{\textit{Defect and misalignment}} \\
        $\delta$ & \texttt{P.delta} & Defect size, $\delta=(R_d/R)^2$ & $\left[0,1\right]$ \\
        $\bar{\mathbf{r}}=(\bar{r}_x,\bar{r}_y)$ & \texttt{P.r\_bar} & Normalized position vector of the defect ($0=$ center, $1=$ edge) & $[0,1]\times [0,1]$ \\
        $\Lambda_{xz}$ & \texttt{P.Lambda\_xz} & 
        $x$-misalignment ($ d\tan\theta_{xz}/u_{\text{ref}}$) & $\left[-2, 2\right]$ \\
        $\Lambda_{yz}$ & \texttt{P.Lambda\_yz} & $y$-misalignment ($ d\tan\theta_{yz}/u_{\text{ref}}$) & $\left[-2, 2\right]$ \\

        \multicolumn{4}{l}{\textit{Mechanics}} \\
        - & \texttt{P.GRAD} & Flag to enable graded stiffness optimization to recover ELS~\cite{Bacca2016} & \texttt{true, false} \\
        $\alpha$ & \texttt{P.alpha} & Stiffness parameter: ratio of backing layer compliance to fibril compliance ($\alpha=0$ represents RBL) & $\left[0, 100\right]$ \\
        $\beta$ & \texttt{P.beta} & Compliance parameter, Eq.~\eqref{eq:beta_alpha} & $\left[1, 125\right]$ \\
        $\nu$ & \texttt{P.nu} & Poisson's ratio of backing layer & $\left[0.3, 0.5\right]$ \\
        $f_c$ & \texttt{P.f\_c} & Critical buckling load & $\left(-\infty,0\right]$ \\
        \multicolumn{4}{l}{\textit{Numerical settings}} \\
        - & \texttt{P.method} & Solver algorithm choice & \texttt{'Matrix', 'FFT'}  \\
        - & \texttt{P.avalanche} & Avalanche detachment rule & \texttt{'sequential', 'batch'} \\
        - & \texttt{P.GRAD\_Cmin} & Smallest admissible $E_f/E_i>0$ & $0.1$ \\
        \end{tabular}
\end{table}

\subsection{Module 1: Geometry and topology (\texttt{geometry.m})}\label{sec:geometry}

\begin{figure}[!h]
    \centering
    \includegraphics[width=0.75\linewidth]{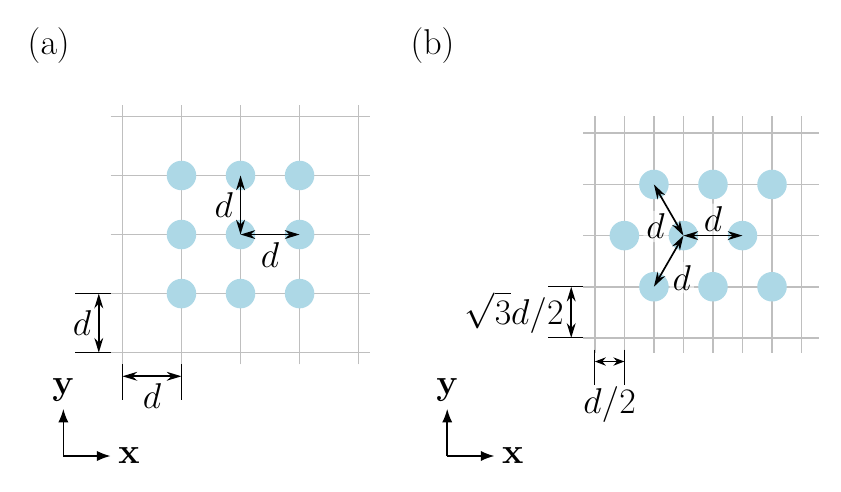}
    \caption{Fibrils are arranged in (a) square or (b) triangular distributions with spacing $d$. In the square distribution, the underlying grid is uniform with spacing $d$ in both directions. The triangular distribution is generated as a subset of a rectangular grid with steps of size $d/2$ and $\sqrt{3}d/2$. As a result, in the case of the triangular lattice, the underlying grid has a double resolution in the $x$ direction.}
    \label{fig:square and triangulare grids}
\end{figure}

The \texttt{geometry.m} module generates the discrete coordinate system for the simulation. For the case of a square lattice, we construct a standard uniform grid where fibrils are located at each node (Fig.~\ref{fig:square and triangulare grids}a). For the triangular lattice, we double the density of the grid by increasing the resolution in one dimension, and then we apply an appropriate boolean mask to select the correct fibril locations (Fig.~\ref{fig:square and triangulare grids}b).

\begin{lstlisting}[style=Matlab-editor, basicstyle=\ttfamily\small, frame=tlr, commentstyle=\color{green!60!black}]
function G = geometry(P)
% Generates grid coordinates and topological masks
% INPUT:
%   P : Config struct (contains problem parameters)
% OUTPUT:
%   G : Geometry struct (contains coords, masks, grid dimensions)
\end{lstlisting}

\subsubsection*{Grid initialization}
We start by defining the grid of indices for both square and triangular fibrillar arrays.
For a square lattice, the grid resolution matches the number of fibrils. For a triangular (hexagonal) lattice, we consider a grid with double resolution along the $x$-axis to avoid using fractional indices.

\begin{lstlisting}[style=Matlab-editor, basicstyle=\ttfamily\small, frame=lr, commentstyle=\color{green!60!black}, firstnumber=last]
    % Determine grid dimensions
    if strcmpi(P.fib_distr, 'triang')
        G.Nx = 2 * P.n; 
        Ny = floor(P.n * 2 / sqrt(3)); G.Ny = Ny + mod(Ny,2);    
    else
        G.Nx = P.n; G.Ny = P.n; % Square lattice maps 1:1
    end
    % Generate the raw integer grid of size Nx x Ny
    [X_grid, Y_grid] = meshgrid(0:G.Nx-1, 0:G.Ny-1);
\end{lstlisting}

\subsubsection*{Mapping to physical coordinates}
Once the integer grid is generated, we convert it into physical coordinates rescaled by the spacing $d$, i.e., $\bar{x}=x/d, \bar{y}=y/d$, with the origin at the center of the grid. For the triangular case, we rescale the $y$-coordinates by $\sqrt{3}/2$ to represent the correct row height, and the $x$-coordinates by 1/2. These are the coordinates $\paren{\bar x_i, \bar y_i}$ that enter the misalignment profile given by Eq.~\eqref{eq:RS displacement - Lambda}.

\begin{lstlisting}[style=Matlab-editor,  basicstyle=\ttfamily\small, frame=lr, commentstyle=\color{green!60!black}, firstnumber=last]
    % Map to physical coordinates (centered at 0)
    X_shift = X_grid - (G.Nx-1)/2;
    Y_shift = Y_grid - (G.Ny-1)/2;
    if strcmpi(P.fib_distr, 'triang')
        X = X_shift / 2; Y = Y_shift * (sqrt(3)/2);
    else
        X = X_shift; Y = Y_shift;
    end
    G.coords = [X(:), Y(:)];
    G.N_grid = numel(X);
\end{lstlisting}

\subsubsection*{Topological masking}
A core feature of the implementation is the use of boolean masks to define the adhesive's topology. Instead of deleting rows from the coordinate matrices - which would break the regular structure required for FFT acceleration - we define logical arrays identifying the grid points that do not host an active fibril (sites that are not valid lattice positions, sites outside the adhesive, and sites inside the defect); they are finally merged into a single array, \texttt{mask\_passive}.

For the square distribution, all grid points are valid, while for the triangular one, valid fibril positions appear in an alternate pattern on the rectangular double-density grid, characterized by the parity of the sum of the indices (Fig.~\ref{fig:square and triangulare grids}).

\begin{lstlisting}[style=Matlab-editor,  basicstyle=\ttfamily\small, frame=lr, commentstyle=\color{green!60!black},firstnumber=last]
    % Lattice mask
    mask_lattice_void = false(size(X_grid));
    if strcmpi(P.fib_distr, 'triang')
        % (row + col) is even (or odd, depending on alignment)
        mask_lattice_void = mod(X_grid + Y_grid, 2) ~= 0;
    end
    G.mask_lattice_void = mask_lattice_void(:);
\end{lstlisting}

Then we apply the adhesive shape (i.e., circular or square) and a macroscopic circular defect~\cite{Agostinelli2025}, and we finally combine all these conditions into a single mask. The number $N_0$ of fibrils of the defect-free adhesive is stored before the defect is applied: it is the normalization count of the force, and the fraction of fibrils actually removed by the defect is $\delta_{\text{eff}}=1-N/N_0$.

\begin{lstlisting}[style=Matlab-editor, basicstyle=\ttfamily\small, frame=lrb, commentstyle=\color{green!60!black}, firstnumber=last]
    % Shape mask (true outside adhesive)
    R = P.n / 2;  % Adhesive radius
    switch lower(P.shape)
        case 'circ'
            r_sq = G.coords(:,1).^2 + G.coords(:,2).^2;
            G.mask_shape = r_sq > R^2; 
        otherwise % Square
            G.mask_shape = abs(G.coords(:,1)) > R | ...
                           abs(G.coords(:,2)) > R;
    end
    G.N0 = sum(~G.mask_lattice_void & ~G.mask_shape);
    % Defect mask (true inside defect)
    G.mask_defect = false(G.N_grid, 1);
    if P.delta > 0
        R_d = sqrt(P.delta) * R;
        dist_sq = (G.coords(:,1) - P.r_bar(1) * R).^2 +...
                  (G.coords(:,2) - P.r_bar(2) * R).^2;
        G.mask_defect = dist_sq < R_d^2;
    end
    % Combine masks
    G.mask_passive = G.mask_lattice_void(:) | G.mask_shape ...
                     | G.mask_defect;
    G.mask_active  = ~G.mask_passive;
    G.N_active = sum(G.mask_active);
    G.delta_eff = 1 - G.N_active / G.N0;
end
\end{lstlisting}

Therefore, the output structure \texttt{G} contains the full grid coordinates and the boolean vector \texttt{G.mask\_active}, which acts as a filter for the linear solver in subsequent modules.

\subsection{Module 2: Kernel construction (\texttt{kernel.m})}\label{sec:kernel}
The \texttt{kernel.m} module builds the mechanical compliance operators required to solve the governing linear system~\eqref{eq:governing_dimensional}, handling the evaluation of both the local fibril compliance and the non-local backing layer interactions. 
The operations are executed in four steps: (i) initialization of constants; (ii) construction of the base backing-layer operator, for which we follow two distinct construction methods, based on the corresponding numerical approach, i.e., an exact dense matrix assembly (feasible for small systems), or a Fourier domain kernel evaluation; (iii) construction of the fibril compliance, which for graded stiffness requires the operator of the previous step; (iv) assembly of the compliance operator.

\begin{lstlisting}[style=Matlab-editor, basicstyle=\ttfamily\small, frame=tlr, commentstyle=\color{green!60!black}]
function K = kernel(P, G)
% Constructs the elasticity operators for the simulation.
% INPUTS:
%   P : Config struct (contains problem parameters)
%   G : Geometry struct (contains coords, masks, grid dimensions)
% OUTPUT:
%   K : Struct containing:
%    .alpha_hat : alpha*(1-nu)*p*d_a/n
%    .C_fib     : [N_grid x 1] Vector of fibril compliances
%    .C_matrix  : [N_active x N_active] matrix (if 'Matrix')
%    .fft_kernel: [2Ny x 2Nx] FFT of base BL kernel (if 'FFT')
%    .map_active_indices: map active indices to full grid
\end{lstlisting}

\subsubsection*{Initialization}
We introduce the constant $16/(3\pi)$ for the self-interaction term of the backing layer (uniform traction on a circular contact of radius $a$), the list of active fibrils, the factor $p$ of the lattice and the coefficient $\hat\alpha$ of Eq.~\eqref{eq:dimless compliance matrix}, which vanishes for the RBL case.

\begin{lstlisting}[style=Matlab-editor, basicstyle=\ttfamily\small, frame=lr, commentstyle=\color{green!60!black}, firstnumber=last]
    SELF = 16 / (3*pi);                % backing-layer self term
    d_a  = P.d_a;  N_act = G.N_active; % simplified notation

    K.map_active_indices = find(G.mask_active);
    coords_act = G.coords(K.map_active_indices, :);
    if strcmpi(P.fib_distr,'triang'), p=sqrt(3); else, p=2; end
    K.alpha_hat = P.alpha * (1-P.nu) * p * d_a / P.n;
\end{lstlisting}

\subsubsection*{Backing-layer operator}
\paragraph{\texttt{'Matrix'} mode.}
When \texttt{P.method = 'Matrix'}, we solve the linear system based on a dense matrix formulation, which is computationally tractable for relatively small arrays. In particular, we construct the matrix of the backing-layer interaction, $\tilde C_{0}^{\text{BL}}$ in Eq.~\eqref{eq:dimensionless compliance}, considering only the currently active fibrils to reduce the computational cost.

\begin{lstlisting}[style=Matlab-editor, basicstyle=\ttfamily\small, frame=lr, commentstyle=\color{green!60!black}, firstnumber=last]
    if strcmpi(P.method, 'Matrix')     % Dense matrix assembly
        dx = coords_act(:,1) - coords_act(:,1)';
        dy = coords_act(:,2) - coords_act(:,2)';
        dist = sqrt(dx.^2 + dy.^2);
        % base operator C0 (built before C_fib)
        C0 = zeros(N_act, N_act);
        off = dist > 1e-9;
        C0(off) = 1 ./ (P.d_a * dist(off));  % off-diagonal: 1/r
        C0(1:N_act+1:end) = SELF;            % diagonal: 16/(3pi)
\end{lstlisting}

\begin{figure}[!h]
    \centering
    \includegraphics[width=1\linewidth]{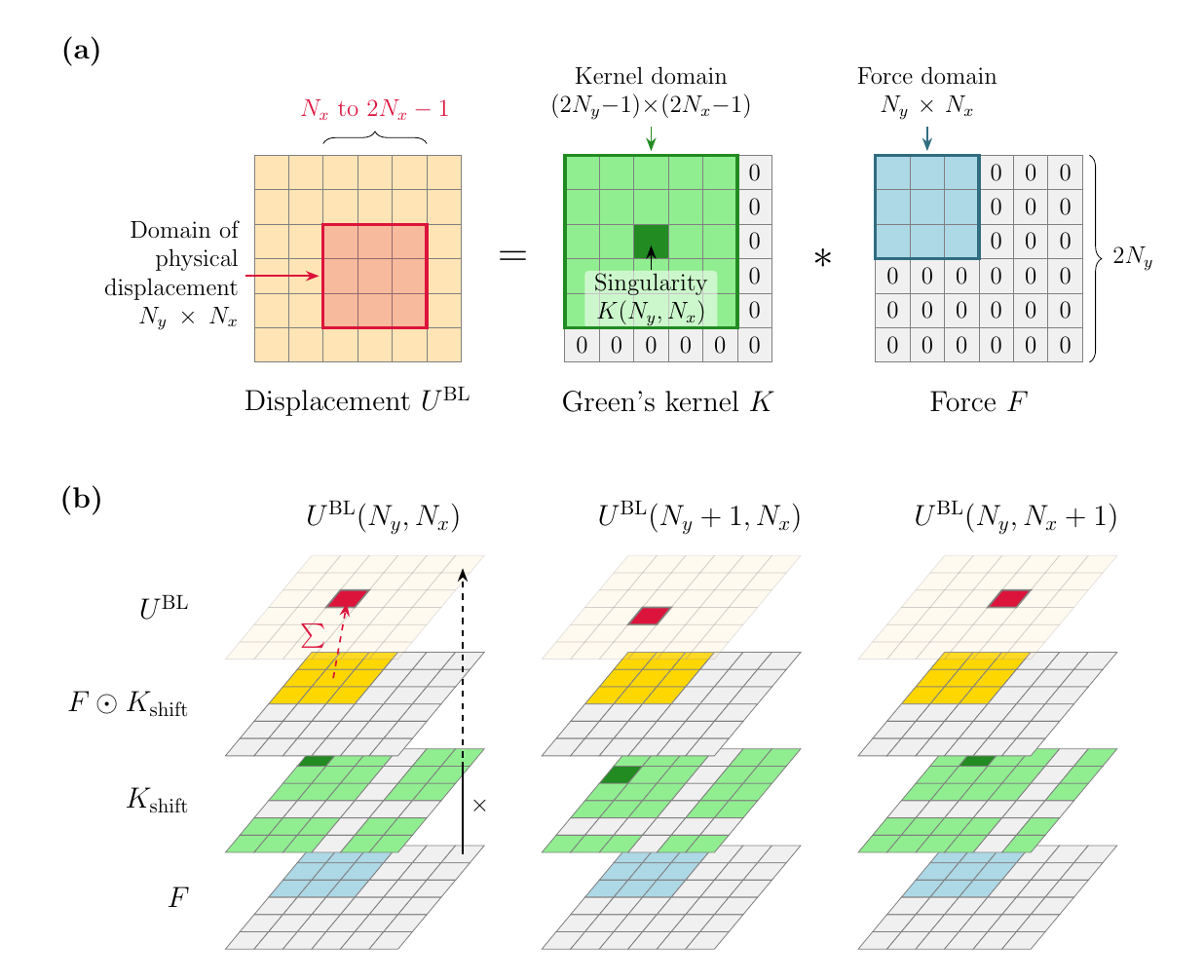}
    \caption{Schematic of the 2D discrete spatial convolution process utilized in the FFT solver.
    (a) To avoid circular convolution artifacts, the physical force matrix $F$ of size $N_y\times N_x$ is zero-padded into a $2N_y \times 2N_x$ domain. The Green's kernel $K$, containing the central singularity, is constructed over a $(2N_y-1) \times (2N_x-1)$ region and zero-padded to match the size of the force matrix. The valid physical displacement of the backing layer, $U^{\text{BL}}$, is extracted from the corresponding $N_y\times N_x$ region of the resulting product. (b) A 3D visualization illustrating the calculation of three elements of the valid physical displacement $U^{\text{BL}}$, showing effective circular shifts of the kernel ($K_\text{shift}$) over the force matrix during the convolution sum.}
    \label{fig:convolution}
\end{figure}

\paragraph{\texttt{'FFT'} mode.}
For large-scale arrays, storing and factoring a dense matrix becomes prohibitive.
Since the Boussinesq Green's function depends only on the relative distance $r_{ij} = ||\mathbf{x}_i - \mathbf{x}_j||$ between interacting points, the backing layer deformation is inherently shift-invariant and the elements of the compliance matrix depend only on the relative distance between fibrils, i.e., $\tilde{C}^{\text{BL}}_{ij} = \tilde{C}^{\text{BL}}(r_{ij})$. On a regular lattice, we can express the matrix-vector product in Eq.~\eqref{eq:nondimensional system} as a spatial convolution. 
We recast the load and displacement vectors $\tilde{\bs{f}}$ and $\tilde{\bs{u}}^{\text{BL}}$ into the matrices $F(x,y)$ and $U^{\text{BL}}(x,y)$, indexed by the fibril coordinates $(x,y)$ on a 2D grid, so that the system can be expressed as a spatial convolution
\begin{equation}\label{eq: system as convolution}
    U^{\text{BL}}(x,y) = \hat{\alpha} \sum_{x',\, y'} K\paren{x-x',y-y'} F\paren{x',y'} = \hat{\alpha} \paren{K * F} (x,y),
\end{equation}
where $K$ is the convolution kernel $K\paren{\Delta x, \Delta y} = \tilde{C}_0^{\text{BL}}\paren{\sqrt{\Delta x^2 + \Delta y^2}}$, with $\Delta x,\Delta y$ the relative coordinates of two lattice sites (Fig.~\ref{fig:convolution}).

Using the convolution theorem, we can evaluate this in the frequency domain as an element-wise multiplication, i.e., 
\begin{equation}
    U^{\text{BL}} = \hat{\alpha} \,\mathcal{F}^{-1} \left\{ \mathcal{F}\{K\} \cdot \mathcal{F}\{F\} \right\}
    \label{eq:fft_convolution}
\end{equation}
where $\mathcal{F}$ and $\mathcal{F}^{-1}$ denote the forward and inverse FFT, respectively.
However, the standard Discrete Fourier Transform implicitly assumes periodic boundary conditions, which would result in circular convolution artifacts, i.e., forces acting on one edge of the adhesive would artificially induce displacements on the opposite edge. To avoid such artifacts, we construct the spatial kernel on a grid of twice the physical grid dimension ($N_{ \text{fft},x} = 2N_x$, $N_{\text{fft},y} = 2N_y$). Consequently, we sample the Green's function on the grid of relative coordinates (its center, at index $(N_y,N_x)$, corresponds to zero separation) and compute its 2D Fast Fourier Transform with the MATLAB function \texttt{fft2}.
The stored kernel does not include the factor $\hat\alpha$, which multiplies the convolution afterwards, so that the backing-layer contribution vanishes for $\alpha=0$ (RBL case).

\begin{lstlisting}[style=Matlab-editor, basicstyle=\ttfamily\small, frame=lr, commentstyle=\color{green!60!black}, firstnumber=last]
    else % FFT convolution kernel
        Nx = G.Nx; Ny = G.Ny; % Dimensions from Geometry module
        % Relative distances range from -(N-1) to (N-1)
        [X, Y] = meshgrid(-(Nx-1):Nx-1, -(Ny-1):Ny-1);
        if strcmpi(P.fib_distr, 'triang')
            X_phys = X / 2; Y_phys = Y * sqrt(3)/2;
        else
            X_phys = X; Y_phys = Y;
        end
        % Calculate Green's function
        R_dimless = d_a * sqrt(X_phys.^2 + Y_phys.^2);
        C_kernel = zeros(size(X));
        % Off-center: 1/r
        valid = R_dimless > 1e-9;
        C_kernel(valid) = 1 ./ R_dimless(valid);
        % Center: Singularity correction 16/(3pi)
        C_kernel(Ny, Nx) = SELF;
        % Fourier transform with padding
        K.N_fft_x = 2*Nx; K.N_fft_y = 2*Ny;
        K.fft_kernel = fft2(C_kernel, K.N_fft_y, K.N_fft_x);
    end
\end{lstlisting}

The backing-layer displacement of a force field defined on the full grid is evaluated by the zero-padded convolution of Eq.~\eqref{eq:fft_convolution}, implemented in the local function \texttt{bl\_apply}. Since the kernel is centered at index $(N_y,N_x)$, the physical $N_y\times N_x$ block of the padded result is the one starting at that index.

\begin{lstlisting}[style=Matlab-editor, basicstyle=\ttfamily\small, frame=tlbr, commentstyle=\color{green!60!black}, numbers=none]
function u_bl = bl_apply(F_grid, G, K)
    F_2D = reshape(F_grid, G.Ny, G.Nx);
    F_tran = fft2(F_2D, K.N_fft_y, K.N_fft_x);
    U_tran = F_tran .* K.fft_kernel;
    U_2D_padded = ifft2(U_tran);
    start_x = G.Nx; end_x = start_x + G.Nx - 1;
    start_y = G.Ny; end_y = start_y + G.Ny - 1;
    U_bl_2D = U_2D_padded(start_y:end_y, start_x:end_x);
    u_bl = real(U_bl_2D(:));
end
\end{lstlisting}
This function is used in the next step, with a unit force on the active fibrils, to compute the interaction potential $\psi_i$ in Eq.~\eqref{eq:optimal graded stiffness} for the optimal graded stiffness, and in the solver to perform the matrix-vector product in Eq.~\eqref{eq:nondimensional system}.

\subsubsection*{Local fibril compliance and graded stiffness}
We implement the fibril compliance in common for both numerical approaches. Assuming that all fibrils have same Young's modulus, the dimensionless fibril compliance matrix reduces to the identity, i.e., $\tilde{C}_{i}^{\text{fib}} = 1$.
When graded stiffness optimization is enabled (\texttt{P.GRAD = true}), we modulate the compliance of each fibril to achieve equal load sharing (ELS) by compensating for boundary edge effects (lack of neighbors) and macroscopic interfacial tilt~\cite{Bacca2016}. In this case, we implement the dimensionless fibril compliance $\tilde{C}_i^{\text{fib}}$ as in Eq.~\eqref{eq:optimal graded stiffness}. 
In particular, the interaction potential $\psi_i$ is evaluated with the backing-layer operator of the previous step: as the row sums of $\tilde C_{0}^{\text{BL}}$ without the diagonal term (\texttt{'Matrix'} mode), or by applying the function \texttt{bl\_apply} to a unit force on the active fibrils (\texttt{'FFT'} mode). 
We check $\tilde C_i^{\text{fib}} \ge \texttt{P.GRAD\_Cmin}$ (Section~\ref{sec:optimal graded stiffness}) and assign zero compliance to passive or defective fibrils to exclude them from the load-bearing calculations.

\begin{lstlisting}[style=Matlab-editor, basicstyle=\ttfamily\small, frame=lr, commentstyle=\color{green!60!black}, firstnumber = 50]
    % Fibril compliance (diagonal term), optionally graded
    K.C_fib = ones(G.N_grid, 1);
    if P.GRAD     % Graded stiffness implementation
        % Compute interaction potential, 'psi' (sum of 1/r)
        if strcmpi(P.method, 'Matrix')
            psi = sum(C0, 2) - SELF;
        else
            ones_act = zeros(G.N_grid, 1); 
            ones_act(K.map_active_indices) = 1;
            u1 = bl_apply(ones_act, G, K);
            psi = u1(K.map_active_indices) - SELF;
        end
        correction = K.alpha_hat*(mean(psi) - psi)+...
          P.Lambda_xz*(mean(coords_act(:,1))-coords_act(:,1))+...
          P.Lambda_yz*(mean(coords_act(:,2))-coords_act(:,2));
        C_act = 1 + correction;
        % Feasibility: E_f/E_i must be positive
        if any(C_act < P.GRAD_Cmin)
            error('Graded stiffness infeasible');
        end
        K.C_fib(K.map_active_indices) = C_act;
    end
    % Impose zero compliance for detached fibrils
    K.C_fib(G.mask_passive) = 0; 
\end{lstlisting}

\subsubsection*{Assembly of the compliance operator}
In the \texttt{'Matrix'} mode, the diagonal elements of the compliance matrix combine the local fibril compliance with the backing layer self-interaction term, while the off-diagonal terms dictate the non-local Boussinesq coupling as in Eq.~\eqref{eq:dimless compliance matrix}.

\begin{lstlisting}[style=Matlab-editor, basicstyle=\ttfamily\small, frame=lrb, commentstyle=\color{green!60!black}, firstnumber=last]
    % Dense matrix assembly ('Matrix' mode)
    if strcmpi(P.method, 'Matrix')
        idx_active = K.map_active_indices;
        K.C_matrix = K.alpha_hat*C0 + diag(K.C_fib(idx_active));
    end
end
\end{lstlisting}

In the \texttt{'FFT'} mode, the matrix is never formed and the products $\tilde C\tilde{\mathbf f}$ are evaluated by combining \texttt{K.C\_fib}, \texttt{K.alpha\_hat} and the convolution with \texttt{K.fft\_kernel}.

\subsection{Module 3: Event-driven solver (\texttt{solver.m})}\label{sec:solver}
The \texttt{solver.m} module performs the quasi-static pull-off simulation. Instead of employing fixed displacement steps, which could require excessive computational time, we adopt an event-driven approach that advances the prescribed displacement to the exact value for the next fibril detachment. The simulation loop ends once all fibrils are detached.

\begin{lstlisting}[style=Matlab-editor, basicstyle=\ttfamily\small, frame=trl, commentstyle=\color{green!60!black}]
function S = solver(P, G, K)
% Performs the quasi-static pull-off simulation.
% INPUTS:
%   P : Configuration struct
%   G : Geometry struct (masks and dimensions)
%   K : Kernel struct (Compliance matrix or FFT kernel)
% OUTPUT:
%   S : Struct containing simulation history
\end{lstlisting}

\subsubsection*{Initialization}
We initialize the history vectors and configure the displacement profiles. To ensure that the prescribed displacement $\hat{u}_0$ is the displacement of one of the first-contact fibrils (Eq.~\eqref{eq:RS displacement}), the tilt displacement vector is shifted by a constant so that its maximum over the initial active set is zero. This holds for any sign of $\Lambda_{xz},\Lambda_{yz}$, adhesive shape, and defect position, and the constant is computed once on $\mathcal{A}_0$. 

\begin{lstlisting}[style=Matlab-editor, basicstyle=\ttfamily\small, frame=rl, commentstyle=\color{green!60!black}, firstnumber=last]
    % Initialize temporary variables
    tol = P.tol_event;   f_c = P.f_c;
    N0 = G.N0;
    mask_attached = ~G.mask_passive;
    u = 0; u_hist = 0; F_hist = 0; 
    in_aval = false;  % flag for avalanche detachment
    % Pre-calculate the TILT component of displacement
    X = G.coords(:,1); Y = G.coords(:,2);      % in units of d
    raw = -(X * P.Lambda_xz + Y * P.Lambda_yz);
    u_tilt = raw - max(raw(G.mask_active));
    % Pre-calculate the FLAT component
    u_flat = ones(G.N_grid, 1);
\end{lstlisting}

\subsubsection*{Linear system solution}
Since the governing equations are linear, the total force acting on any fibril can be determined using the principle of superposition. We solve the system twice per iteration: once for a uniform flat displacement ($\hat{u}=1$) and once for the fixed spatial tilt profile. 
Once the individual response components are known, the total normalized force on fibril $i$ is calculated as $\tilde{f}_i = \hat{u}_0 \tilde{f}_{\text{flat},i} + \tilde{f}_{\text{tilt},i}$.

\begin{lstlisting}[style=Matlab-editor, basicstyle=\ttfamily\small, frame=rl, commentstyle=\color{green!60!black}, firstnumber=last]
    f_flat_prev = zeros(G.N_grid, 1); 
    f_tilt_prev = zeros(G.N_grid, 1);
    while any(mask_attached)
        f_guess = [f_flat_prev, f_tilt_prev];
        u_cur   = [u_flat, u_tilt]; 
        % solve two systems
        Fs = solve_system(P,G,K,mask_attached,u_cur,f_guess);
        f_flat = Fs(:,1); f_tilt = Fs(:,2);
        f_flat_prev = f_flat; f_tilt_prev = f_tilt;
        % calculate solution by linear superposition
        f_cur = u * f_flat + f_tilt;
        fmax = max(f_cur(mask_attached));
\end{lstlisting}

Here, the function \texttt{solve\_system} includes two distinct solver algorithms, depending on the configuration option \texttt{P.method}. 
\begin{itemize}
    \item When \texttt{P.method='Matrix'} we extract the sub-matrix corresponding only to the currently attached fibrils and compute the solution by a single Cholesky factorization shared by the two systems, which also tests positive definiteness.
    \item When \texttt{P.method='FFT'} we employ a Preconditioned Conjugate Gradient (PCG) solver with a Jacobi preconditioner, utilizing the Fourier-domain spatial convolution operator defined in the kernel to perform highly efficient matrix-vector products on large grids. By default we use a relative tolerance \texttt{P.pcg\_rtol}$=10^{-10}$, and at most \texttt{P.pcg\_maxiter}$=1000$ iterations.
\end{itemize}

\begin{lstlisting}[style=Matlab-editor, basicstyle=\ttfamily\small, frame=tbrl, commentstyle=\color{green!60!black},numbers=none]
function F = solve_system(P, G, K, mask_attached, RHS, X0)
    idx = find(mask_attached);
    nrhs = size(RHS, 2);
    F = zeros(G.N_grid, nrhs);
    if strcmpi(P.method, 'Matrix') % Cholesky factorization
        [~, pos] = ismember(idx, K.map_active_indices);
        C_sub = K.C_matrix(pos, pos);
        [R, flag] = chol(C_sub);
        if flag ~= 0
            error('Compliance matrix is not positive definite.');
        end
        % Solve and map result to full grid
        F(idx, :) = R \ (R' \ RHS(idx, :)); 
    else     % Solves linear systems iteratively using PCG
        A_fun = @(f) matvec_fft_operator(f, idx, G, K);
        dterm = K.C_fib(idx) + K.alpha_hat * 16/(3*pi);
        M_fun = @(r) r ./ dterm;  % Jacobi preconditioner
        for k = 1:nrhs
            b = RHS(idx, k);            % Setup RHS
            if ~any(b), continue; end   % Trivial right-hand side
            f0 = X0(idx, k);            % Setup initial guess
            f =pcg(A_fun,b,P.pcg_rtol,P.pcg_maxiter,M_fun,[],f0);
            F(idx, k) = f; % Map result to full grid
        end
    end
end

function u_out = matvec_fft_operator(f_in, mask_attached, G, K)
    % Expand input vector (active subset) to full grid
    F_grid = zeros(G.N_grid, 1); 
    F_grid(mask_attached) = f_in;
    % Backing-layer displacement via zero-padded FFT convolution
    u_bl = bl_apply(F_grid, G, K);
    % Add local elasticity (fibril stretching)
    u_fib = K.C_fib .* F_grid;
    u_total = K.alpha_hat * u_bl + u_fib; 
    % Reduce back to the attached subset
    u_out = u_total(mask_attached);
end
\end{lstlisting}

\subsubsection*{Critical event detection, avalanche handling and state update}
Since detachment occurs when $\tilde{f}_i = 1$, the critical macroscopic displacement $\hat{u}_{\text{crit},i}$ required to pull off the $i$-th fibril is given by
\begin{equation}\label{eq:critcal displacement}
\hat{u}_{\text{crit},i} = \frac{1 - \tilde{f}_{\text{tilt},i}}{\tilde{f}_{\text{flat},i}}.
\end{equation}

Therefore, if the current configuration is stable, i.e., $\max_i\tilde f_i<1$ (within tolerance), we record the post-detachment force and identify the next detachment event by finding the minimum critical displacement among all currently active fibrils with $\tilde{f}_{\text{flat},i} > 0$. Then, we advance the displacement to the next detachment, store the pre-event force, and initiate the avalanche detachment.

If, at the current displacement, the most loaded fibril carries $\tilde f_i\ge1$, the detachment of a previous fibril has transferred enough load to the neighbors to push them beyond their capacity. For \texttt{P.avalanche = 'sequential'}, we detach the most loaded fibril (and those carrying the same load) without advancing the global displacement $\hat u_0$, and we recalculate the force distribution. This procedure ensures that the overloaded fibrils are removed in the correct order. Alternatively, for \texttt{P.avalanche = 'batch'}, we remove all the overloaded fibrils simultaneously, providing a fast approximation of the detachment sequence. This is repeated until either we reach a stable configuration ($\max_i\tilde f_i<1$) or all fibrils are detached.

Therefore, the history contains two points at each event displacement, which reproduces the sawtooth response. Compressive forces are limited by the buckling force \texttt{P.f\_c} only in the reported force (the equilibrium is not re-solved, so results are approximate if the bound is ever active). The total force is normalized by the nominal maximum force of the defect-free adhesive, $N_0 f_{\text{max}}$.

\begin{lstlisting}[style=Matlab-editor, basicstyle=\ttfamily\small, frame=brl, commentstyle=\color{green!60!black}, firstnumber=33]
        % Stable at the current displacement
        if fmax < 1-tol
            if in_aval % stop avalanche: post-detachment force
                u_hist(end+1) = u;
                if isfinite(f_c) 
                    f_cur(f_cur < f_c) = f_c; 
                end
                F_hist(end+1) = sum(f_cur(mask_attached))/N0;
                in_aval = false;
            end
            % Critical event detection
            critical_disps = inf(G.N_grid, 1);
            valid = mask_attached & (f_flat > eps);
            numerator = 1.0 - f_tilt(valid);
            denominator = f_flat(valid);
            critical_disps(valid) = numerator ./ denominator;
            % Find nearest future event
            u = max(min(critical_disps),u);
            f_cur = u * f_flat + f_tilt;
            if isfinite(f_c) 
                f_cur(f_cur < f_c) = f_c; 
            end
            % pre-detachment force
            F_hist(end+1) = sum(f_cur(mask_attached))/N0;   
            u_hist(end+1) = u;
            in_aval = true;
            fmax = max(f_cur(mask_attached));
        end
        % Detach the most loaded fibrils
        if strcmpi(P.avalanche, 'batch') % batch detachment
            sel = mask_attached & (f_cur >= 1 - tol);
        else                             % sequential detachment
            sel = mask_attached & (f_cur >= fmax * (1 - tol));
        end
        mask_attached = mask_attached & ~sel;
    end
    % All fibrils detached: post-avalanche force is zero
    if in_aval && ~any(mask_attached)
        u_hist(end+1) = u; F_hist(end+1) = 0;
    end
    % Prepare output struct
    S.u_history = u_hist; S.F_history = F_hist;
    [S.F_max, idx_max] = max(F_hist);
    S.u_at_Fmax = u_hist(idx_max);
end
\end{lstlisting}

\subsection{Module 4: Post-processing (\texttt{output.m})}\label{sec:output}
The \texttt{output.m} module manages post-processing for the simulation, providing real-time console summaries, graphical visual representations, and automated data archiving.
In particular, the module has three main functions: (i) console logging; (ii) graphical plotting of the force-displacement response, and 2D topological map of the adhesive; (iii) structured data archiving to export run parameters and results.

\section{Benchmarks and applications}
In this section, we verify the implemented model against analytical benchmarks~\cite{Long2008,Bacca2016} and show some results for two specific examples.

\subsection{The case of a rigid backing layer with misalignment}
Assuming that the backing layer is infinitely rigid ($E\to\infty$, that is $\hat \alpha = 0$) and that fibrils have uniform stiffness ($E_i=E_f$, $\forall i$), the compliance matrix in Eq.~\eqref{eq:nondimensional system} reduces to the identity, $\tilde C_{ij}= \delta_{ij}$, so that fibrils are mechanically uncoupled and $\tilde{f}_i = \hat{u}_i$. From Eq.~\eqref{eq:RS displacement - Lambda},
\begin{equation}
    \tilde f_i=\hat u_0-\tau_i, \qquad \tau_i=(\bar x_i-\bar x^*)\Lambda_{xz}+(\bar y_i-\bar y^*)\Lambda_{yz}\ge0,
\end{equation}
where $\tau_i$ is the stretch of the $i$-th fibril relative to those that are initially the most stretched, in units of $u_{\text{ref}}$. Since each fibril $i$ detaches when $\tilde f_i = 1$, this occurs at the displacement $\hat{u}_0 = 1+\tau_i$, and does not influence the force of the other fibrils. Thus, we can sort the fibrils in the order of detachment based on their offsets, i.e., $0 =\tau_{(1)}\le\tau_{(2)}\le\dots\le\tau_{(N)}$, so that, just before the $k$-th fibril detaches (for $\hat u_0=1+\tau_{(k)}$) all the fibrils $j\ge k$ are attached, and the total force is
\begin{equation}\label{eq:force at k-th fibril detachment}
    \bar F_k=\frac{1}{N_0}\sum_{j=k}^{N}\left[1-\left(\tau_{(j)}-\tau_{(k)}\right)\right],
\end{equation}
where some terms may be negative, for $\tau_{(j)}-\tau_{(k)}>1$, corresponding to compressed fibrils (assuming no buckling, $f_c=-\infty$).

The pull-off force is found by maximizing the total force over all detachments, i.e.,
\begin{equation}\label{eq:maximizing force}
    \bar{F} = \max_k \bar F_k ,
\end{equation}
and the corresponding critical displacement is 
\begin{equation}\label{eq:critical displacement maximizing force}
    \hat u_0^{*}=1+\tau_{(k^*)}, \qquad k^* = \underset{k}{\arg\max}\,  \bar F_k . 
\end{equation}

\paragraph{Square lattice, square adhesive.} In the special case of a defect-free $n\times n$ adhesive with a square distribution of fibrils and a misalignment along one axis $\Lambda = |\Lambda_{xz}|$ (or $\Lambda = |\Lambda_{yz}|$), the detachment front propagates perpendicularly to the tilt direction, one column at a time. All fibrils in the $i$-th column have an offset $\tau_i = i\Lambda$, $i=0,\dots,n-1$, and with $c$ columns still attached, Eqs.~\eqref{eq:force at k-th fibril detachment}-\eqref{eq:critical displacement maximizing force} give
\begin{equation}\label{eq:RBL square}
    \bar F_c=\frac{c}{n}\left[1-\frac{\Lambda\,(c-1)}{2}\right], \qquad \bar F = \bar F_{c^*}=\max_{c=1,\dots,n}\bar F_c, \qquad \hat u_0^*=1+(n-c^*)\Lambda.
\end{equation}
The continuous extension of $\bar F_c$ reaches its maximum value at $c=c^*:=1/\Lambda+1/2$. Therefore, if $c^* < n$, the force peak is reached after $n-c^*$ columns have detached; otherwise, the maximum is achieved at the very first detachment ($c^*=n$). Thus, the maximum force and the corresponding critical displacements are approximated by
\begin{equation}\label{eq:maximum force and critical disp}
    \bar F \approx
    \begin{cases}
    1-\frac{(n-1)\Lambda}{2}, & \text{if }\; n\Lambda < \paren{1-\frac{1}{2n}}^{-1}, \\
    \frac{(\Lambda+2)^2}{8n\Lambda}, & \text{else},
    \end{cases}
    \;
    \hat u_0^* \approx
    \begin{cases}
    1, & \text{if }\; n\Lambda < \paren{1-\frac{1}{2n}}^{-1}, \\
    \Lambda \paren{n-\frac{1}{2}}, & \text{else}.
    \end{cases}
\end{equation}

We obtain the limit case of a finite misalignment on a continuous adhesive by fixing the total stretch difference across the adhesive, $n\Lambda = \text{const}$, while increasing its size $n\to \infty$, for which we get
\begin{equation}\label{eq:RBL continuum square}
    \bar F_\infty(n\Lambda)=
    \begin{cases}
        1-n\Lambda/2, & \text{if }\; n\Lambda < 1,\\
        1/(2n\Lambda), & \text{if }\; n\Lambda\ge1,
    \end{cases}
    \qquad
    \hat u_{0,\infty}^* (n\Lambda) = \max\braces{1, n\Lambda}
\end{equation}

\begin{figure}[!h]
	\centering
	\includegraphics[width=1\textwidth]{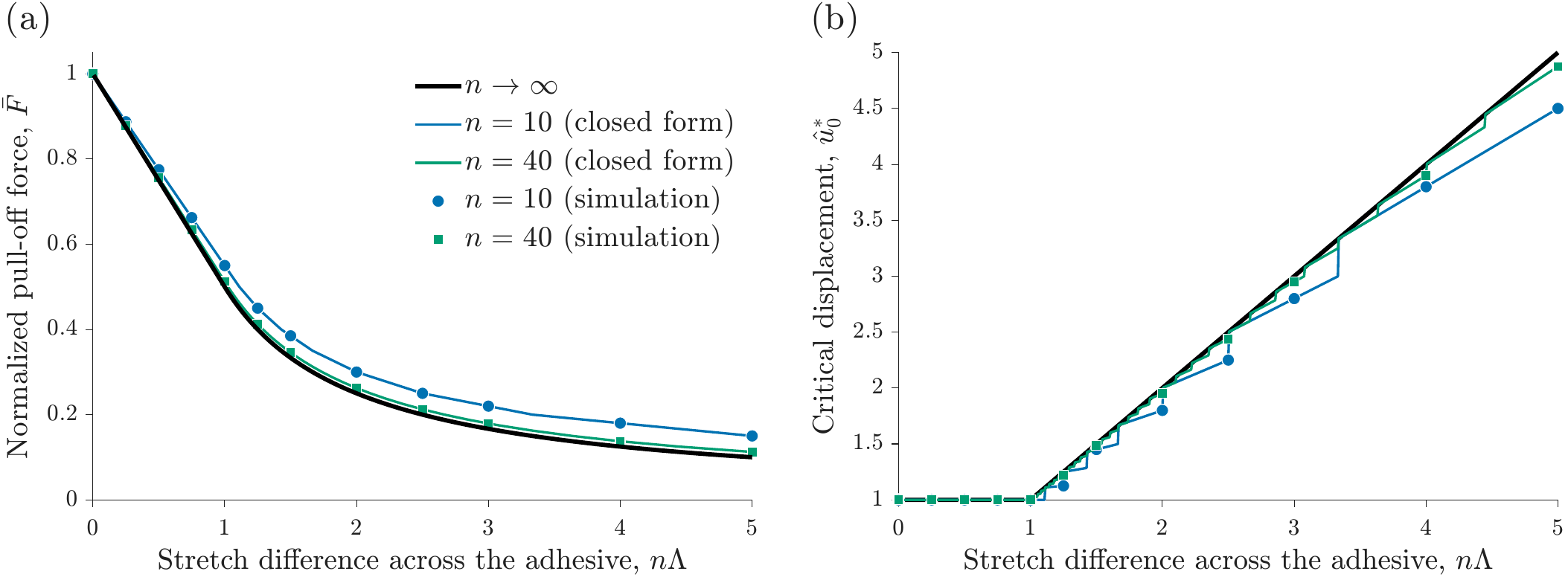}
	\caption{Benchmark of a square distribution of $n\times n$ fibrils on a rigid backing layer, with misalignment along $x$, for $n=10,\,40$ ($\alpha=0$, uniform fibrils, $\tilde d=2.5$, $\delta=0$). (a) Normalized pull-off force $\bar{F}$ and (b) displacement at peak force $\hat u_0^{*}$, as functions of the total stretch difference $n\Lambda$ across the adhesive. Simulations (markers) are compared against the closed form solution given by Eq.~\eqref{eq:RBL square} (colored lines).  Black lines denote the continuum limit $n\to\infty$ at fixed $n\Lambda$, Eq.~\eqref{eq:RBL continuum square}.}
	\label{fig:verification RBL}
\end{figure}

Figure~\ref{fig:verification RBL} compares the simulated pull-off force and the displacement at peak force with these analytical results for a square adhesive. Simulations reproduce the discrete closed form~\eqref{eq:RBL square} to machine precision, and the curves approach the continuum limit~\eqref{eq:RBL continuum square} as $n$ increases at fixed $n\Lambda$.

\subsection{The case of a defect-free continuous adhesive}
\begin{figure}[!h]
	\centering
	\includegraphics[width=1\textwidth]{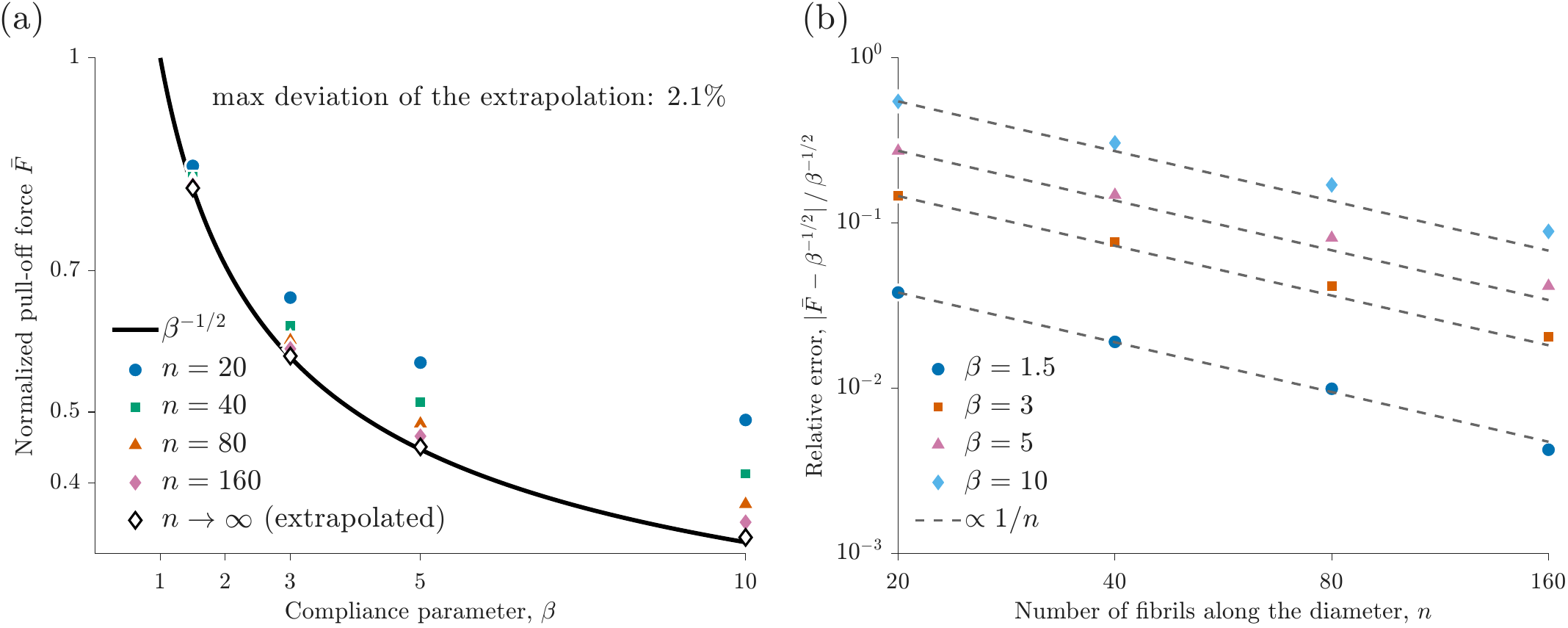}
	\caption{Continuum limit of the discrete model without misalignment ($\Lambda=0$) and defects ($\delta=0$): comparison with the law $\bar F=1/\sqrt\beta$ for a continuous adhesive on an elastic half-space~\cite{Long2008,Agostinelli2025}. Circular patches on a square lattice, $\tilde d=2.5$, $\nu=0.5$, uniform fibrils; $\beta$ (hence $\alpha$) is kept fixed while the number of fibrils along the diameter $n$ increases. (a) Pull-off force as a function of $\beta$ for $n=20,40,80,160$ (colored markers) compared with $1/\sqrt\beta$ (black line); the extrapolation to $n\to\infty$ is obtained by a linear fit of $\bar F$ against $1/n$ over $n=40,80,160$. (b) Relative error with respect to $1/\sqrt\beta$ as a function of $n$ for each value of $\beta$ (log--log scale); dashed lines are all proportional to $1/n$.}
	\label{fig:verification Long}
\end{figure}

For aligned loading, the adhesion strength of a continuous elastic foundation without defects is characterized by the single dimensionless parameter $\beta$, which describes the compliance of the fibril array relative to that of its backing layer~\cite{Long2008,Agostinelli2025}. In particular, the normalized pull-off force is given by
\begin{equation}\label{eq:pull-off force continuum elastic foundation}
    \bar{F} = \frac{1}{\sqrt{\beta}},
\end{equation}
where $\beta \to 1$ corresponds to the RBL limit, providing ELS, while $\beta\gg 1$ for a compliant BL, with load concentrations at the edge of the adhesive.
In the discrete model, the continuum limit is $n\to\infty$ at fixed $\alpha$ (hence fixed $\beta$): the number of fibrils along the diameter grows, the fibril spacing vanishes with respect to the adhesive size, and $\hat\alpha=\alpha(1-\nu)p\tilde d/n \to0$. Figure~\ref{fig:verification Long} compares the simulated pull-off force of circular adhesives with $n=20$--$160$ and $\beta=1.5$--$10$ with the scaling law~\eqref{eq:pull-off force continuum elastic foundation}. The simulated force decreases monotonically with $n$ and approaches the law from above, with an error that decreases approximately as $1/n$ (Fig.~\ref{fig:verification Long}b). A linear fit of $\bar F$ against $1/n$ over the three largest patches ($n=40,80,160$) gives values within about $0.3\%$ of $1/\sqrt\beta$ for $\beta\le3$ and within about $2.1\%$ for the most compliant case, $\beta=10$ (Fig.~\ref{fig:verification Long}a). At fixed $n$, the discrepancy between $\bar F$ and $1/\sqrt{\beta}$ increases with $\beta$. For example, at $n=160$, the relative error is about $9\%$ for $\beta=10$, and about $0.4\%$ for $\beta=1.5$. These results indicate that finite-size (discreteness) effects are relevant for compliant backing layers, and that the discrete model converges to the continuum law as $1/n$.

\subsection{Examples of applications}
\begin{figure}[!h]
    \centering
    \includegraphics[width=1\textwidth]{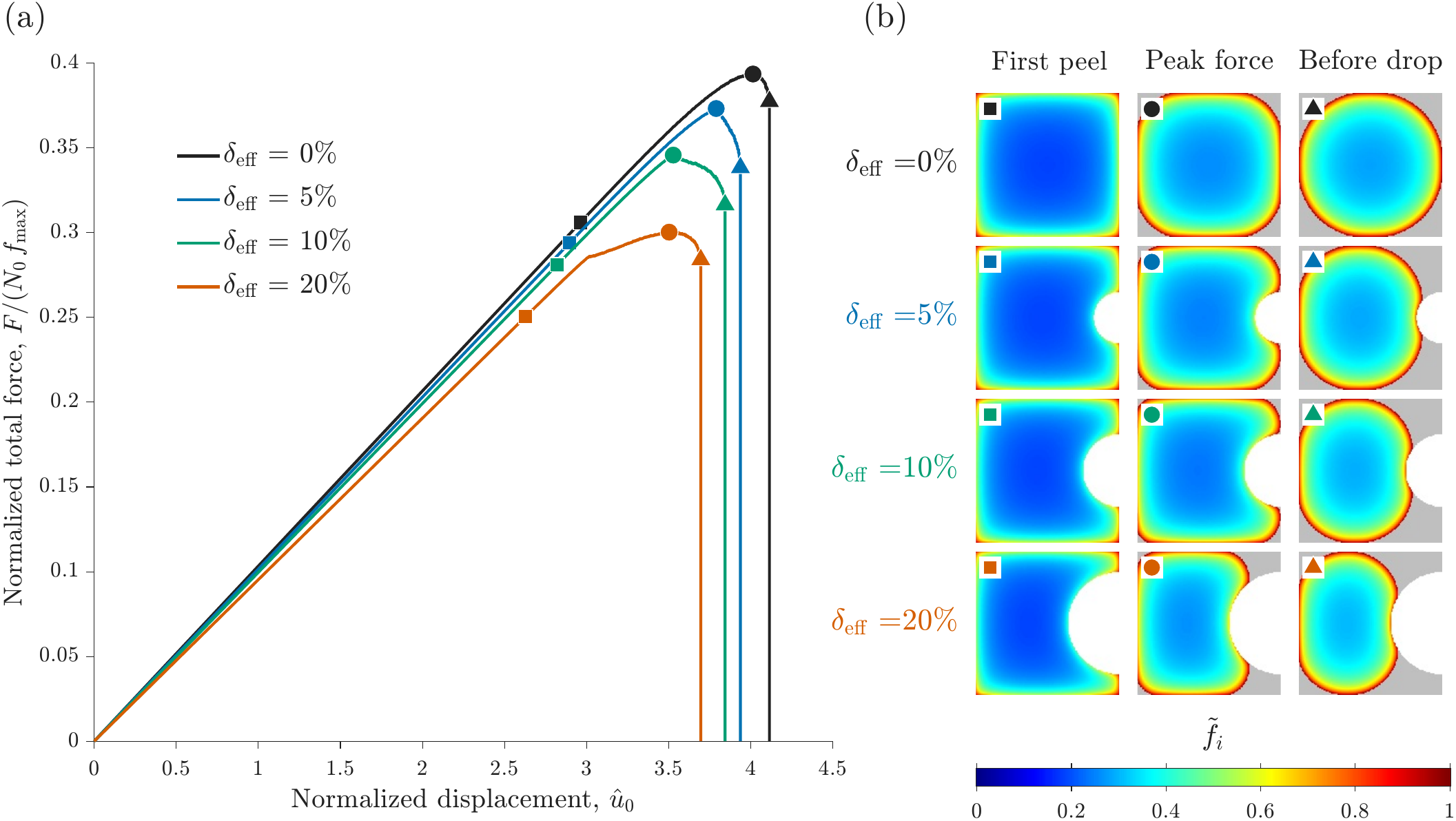}
    \caption{Effect of initial contact-defect size on fibrillar adhesion under aligned tensile loading. The adhesive is a square lattice of $200\times 200$ fibrils with a semicircular defect centered at the right edge, removing $\delta_\text{eff}=0\%$, $5\%$, $10\%$, and $20\%$ of the total fibrils. All cases assume uniform fibril stiffness, $\tilde d=2.5$, $\beta=5$, $\nu=0.5$, and zero misalignment ($\Lambda_{xz}=\Lambda_{yz}=0$).
 (a) Normalized force–displacement responses. The total force $F=\sum f_i$ is normalized by the nominal force of the defect-free adhesive.
 For each curve, the markers indicate the first detachment (squares), peak force (circles), and the state immediately before the largest force drop after the peak.
 (b) Corresponding force distributions in the remaining attached fibrils, in the states marked in (a). Colors indicate the normalized force $\tilde{f}_i= f_i/f_\text{max}$ carried by each attached fibril. White regions represent the initial contact defect, while gray regions represent fibrils that detached during loading.}
    \label{fig:example1}
\end{figure}

\begin{figure}[!h]
    \centering
    \includegraphics[width=1\textwidth]{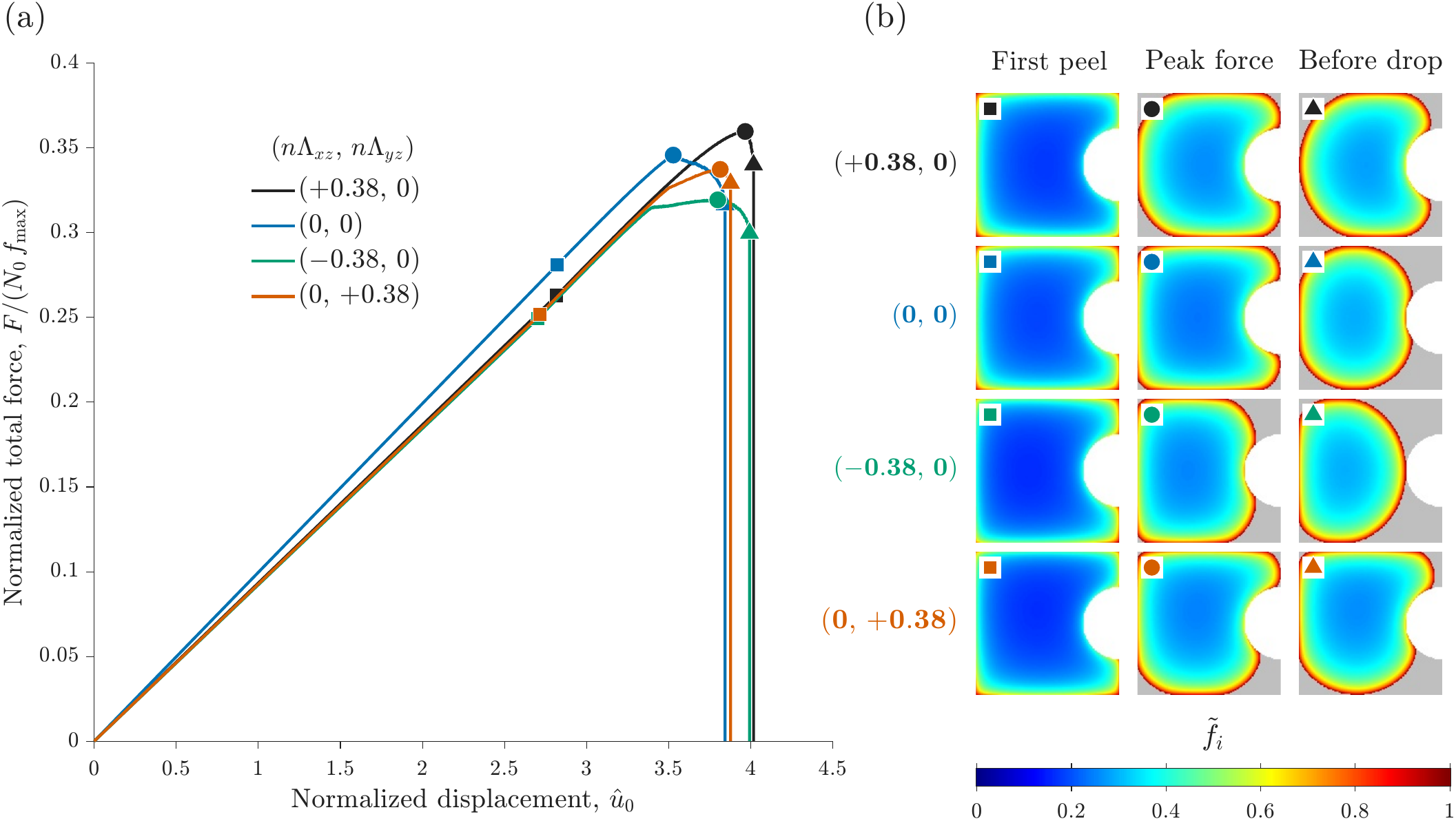}
    \caption{Effect of interfacial misalignment on fibrillar adhesion in the presence of a contact defect. The misalignment conditions are expressed in terms of the stretch difference across the adhesive along $x$ and $y$, $(n\Lambda_{xz},n\Lambda_{yz})$. The adhesive is a square lattice of $200\times 200$ fibrils with a semicircular defect centered at the right edge, removing  $\delta_\text{eff}=10\%$ of the total fibrils.
    All cases assume uniform fibril stiffness, $\tilde d=2.5$, $\beta=5$, $\nu=0.5$. 
    (a) Normalized force–displacement responses. The total force $F=\sum f_i$ is normalized by the nominal force of the defect-free adhesive. The maximum pull-off force is achieved when the misalignment stretches most the fibrils far from the defect, effectively compensating for the load concentration induced by the defect. 
    For each curve, the markers indicate the first detachment (squares), peak force (circles), and the state immediately before the largest force drop after the peak (triangles).
    (b) Corresponding force distributions in the remaining attached fibrils, in the states marked in (a). Colors indicate the normalized force $\tilde{f}_i=f_i/f_\text{max}$ carried by each attached fibril, using a common scale from 0 to 1. White regions represent the initial contact defect, while gray regions represent fibrils that detached during loading.}
    \label{fig:example2}
\end{figure}

To show the potential of the present framework, we consider two case studies. Figure~\ref{fig:example1} shows the effect of the defect size on fibrillar adhesion under aligned tensile loading, revisiting previous results for a different geometry~\cite{Agostinelli2025}. Figure~\ref{fig:example2} shows the effect of interfacial misalignment in the presence of a macroscopic contact defect, a previously unexplored scenario, to our knowledge. For a defect at the edge of the adhesive, the maximum pull-off force corresponds to the case where the misalignment is such that the most stretched fibrils are located on the opposite edge, effectively compensating for the initial load concentration around the defect.

\section{Conclusion}
In this work, we have introduced an open-source computational framework for simulating the quasi-static detachment of bio-inspired fibrillar adhesives with different properties regarding the topological arrangement of fibrils, interfacial misalignment, and macroscopic defects.  
We provide two solvers: a direct method based on dense-matrix factorization for small-scale systems, and an FFT-accelerated Preconditioned Conjugate Gradient approach that efficiently handles large-scale arrays. To ensure high accessibility, we implement the framework in both MATLAB and Python, with the latter featuring a Graphical User Interface (GUI), to facilitate rapid prototyping and educational exploration. 

Future extensions of the present framework could consider the viscoelastic behavior of fibrillar arrays to include rate effects on load-sharing and adhesion performance~\cite{li2023,liang2025,wang2026}.

These models provide the community with a tool for investigating flaw tolerance and contact splitting in fibrillar adhesives. We anticipate that this software suite could serve as a high-throughput data generator for training future machine-learning algorithms and accelerating the design of next-generation reversible adhesives.

\section*{Code availability}
All codes are available at  
\url{https://github.com/daniele-agostinelli/fibrillar-adhesive}.

\section*{Acknowledgments}
MS and MB work was supported by the Natural Sciences and Engineering Research Council of Canada (NSERC), grant RGPIN-2025-07085.

\newpage
\bibliographystyle{elsarticle-num} 
\bibliography{references}

\end{document}